\documentclass[aps,prl,twocolumn,superscriptaddress,nofootinbib]{revtex4-2}
\pdfoutput=1
\usepackage{amsmath,amssymb,bm,graphicx,booktabs}
\usepackage[colorlinks=true,allcolors=blue]{hyperref}
\usepackage{orcidlink}
\usepackage{lineno}

\newcommand{\TD}{\rho^{\mathrm{TD}}}

\usepackage{orcidlink}

\begin{document}
\title{Missing $L_3$-Shell Electron Capture of $^{123}$Te and the Breakdown of Lepton–Nucleus Factorization}

\author{M. Cadeddu \orcidlink{0000-0002-3974-1995}}
\email{matteo.cadeddu@ca.infn.it}
\affiliation{Istituto Nazionale di Fisica Nucleare (INFN), Sezione di Cagliari,
	Complesso Universitario di Monserrato - S.P. per Sestu Km 0.700,
	09042 Monserrato (Cagliari), Italy}
\author{N. Cargioli \orcidlink{0000-0002-6515-5850}}
\email{nicola.cargioli@ca.infn.it}
\affiliation{Istituto Nazionale di Fisica Nucleare (INFN), Sezione di Cagliari,
	Complesso Universitario di Monserrato - S.P. per Sestu Km 0.700,
	09042 Monserrato (Cagliari), Italy}
\author{L. Ferro \orcidlink{0009-0002-1698-3710}}
\email{luca.ferro@ca.infn.it}
\affiliation{Dipartimento di Fisica, Universit\`a degli Studi di Cagliari, and INFN, Sezione di Cagliari, 09042 Monserrato, Italy}
\affiliation{Istituto Nazionale di Fisica Nucleare (INFN), Sezione di Cagliari,
	Complesso Universitario di Monserrato - S.P. per Sestu Km 0.700,
	09042 Monserrato (Cagliari), Italy}
\author{F. Iachello \orcidlink{0000-0001-7554-3075}}
\email{francesco.iachello@yale.edu} 
\affiliation{Center for Theoretical Physics, Sloane Physics Laboratory, Yale University, New Haven, CT 06520, United States of America}
\author{O. Ni\c{t}escu \orcidlink{0000-0002-9598-8415}}
\email{ovidiu.nitescu@nipne.ro}

\affiliation{“Horia Hulubei” National Institute of Physics and Nuclear Engineering, 30 Reactorului, POB MG-6, RO-077125 Bucharest-M\u{a}gurele, Romania}

\date{\today}

\begin{abstract}
Ratios of electron-capture rates from different atomic shells are usually regarded as free of nuclear-structure uncertainties, because a single nuclear matrix element factorizes out of all shells.
The second-forbidden unique electron-capture transition
$^{123}\mathrm{Te}(1/2^+)\to{}^{123}\mathrm{Sb}(7/2^+)$ is predicted to proceed dominantly from the $L_3$ shell, $L_3/K\simeq 358$. The CUORE experiment instead finds no evidence for $L_3$ capture and sets $L_3/K<0.21\,(90\%\,\rm C.L.)$, a suppression by more than three orders of magnitude. We show that the standard factorized treatment fails for this transition: the exact leptonic kernels of different shells differ at the percent level and therefore weight the nuclear transition density differently across the nuclear volume, making capture ratios sensitive to its radial structure.
The CUORE bound requires a sign-changing nuclear transition density, which we realize with Woods-Saxon orbitals motivated by the interacting boson-fermion model.
Independently of the specific radial structure of the transition density,  the observed $L_3/K$ suppression implies strong suppression in unmeasured shells, most notably a reduction of the total $M$-shell capture by more than an order of magnitude.
This establishes forbidden electron capture as a direct test of radial lepton-nucleus factorization, with implications also for beta decay and neutrino-capture calculations.
\end{abstract}

\maketitle
\paragraph{Motivation.---}
Weak nuclear transitions are among the most sensitive probes of fundamental physics: they fix the quark-mixing element $V_{ud}$~\cite{Gorchtein:2023naa}, calibrate solar and radiochemical neutrino detectors~\cite{PhysRevC.56.3391}, and underpin searches for neutrinoless double-beta decay~\cite{RevModPhys.95.025002}. Nearly every calculation of a nuclear weak rate, from beta decay and electron capture (EC) to neutrino capture in detectors, rests on a simple assumption: that the lepton wave functions can be separated from a single nuclear matrix element~\cite{Bambynek1977}.
However, the possible failure of the factorization has been recently discussed~\cite{Cadeddu2025} in the interpretation of allowed transitions such as those behind the gallium anomaly~\cite{Elliott:2023xkb,Giunti:2010zu}, the deficit of neutrino-capture events on $^{71}$Ga observed with intense radioactive sources~\cite{1999127,SAGE:2009eeu,PhysRevC.105.065502,Cadeddu:2025pue}, and the radial distribution of the weak charge has been shown to matter for superallowed beta decays~\cite{Seng:2023cgl}.\\
In EC, the nucleus captures a bound atomic electron, $e_b^-$; a proton is converted into a neutron and an electron neutrino is emitted. In this context, factorization is particularly useful for ratios of capture rates, in which the common nuclear matrix element cancels.
While allowed EC transitions are relatively common and have been shown to depend only mildly on nuclear structure~\cite{Cadeddu:2026apw}, higher-order forbidden transitions are strongly suppressed and difficult to measure, although they provide sensitive tests of nuclear-structure models and of the weak interaction.
Second-forbidden unique transitions, with a nuclear spin change of $\Delta J=3$ and no change in parity, have exceptionally long half-lives.

Here we consider
\begin{equation}
e_b^-+{}^{123}\mathrm{Te}(1/2^+)\to{}^{123}\mathrm{Sb}(7/2^+)+\nu_e,
\label{eq:process}
\end{equation}
which has been studied extensively, both experimentally~\cite{Alessandrello:2002ag} and theoretically~\cite{Bianchetti:1996jx,PhysRevC.64.064312}, and is now accessible with the large tellurium-based cryogenic detectors of the CUORE experiment~\cite{CUORE:Te123}. The standard theory predicts that this transition proceeds predominantly via capture from the \(L_3\) shell, yielding a capture ratio relative to the \(K\) shell of \(L_3/K\simeq358\), whereas CUORE finds no evidence for this branch and sets \(L_3/K<0.21\) $(90\%\,\rm C.L.)$~\cite{CUORE:Te123}, corresponding to a suppression by at least a factor of \(1.7\times10^3\).
Because the factorization of the leptonic and nuclear contributions makes the nuclear matrix element independent of the atomic shell, its contribution cancels in the \(L_3/K\) ratio, so changing the nuclear matrix element or the effective axial coupling $(g_A)_\text{eff}$ cannot explain the observed suppression. The \(^{123}\mathrm{Te}\) transition thus provides a particularly clean test of this factorization, as different atomic shells probe the same nuclear transition through distinct leptonic radial wave functions.

In this Letter, we show how retaining the full leptonic radial dependence can account for this discrepancy within the dominant unique-transition contribution, and derive its consequences for the other atomic shells. 
Our work goes beyond the already discussed radial corrections to the lepton wave functions inside the nucleus in the general beta-decay formalism~\cite{BehrensBuhring1982,Horiuchi2023} and in modern EC calculations~\cite{n6d8-cmcg}, because, when the leading radial moment of the transition density nearly cancels, few-percent differences between the leptonic weights of different shells turn into orders-of-magnitude differences between shell ratios.

\paragraph{Each shell weighs the nucleus differently.---}
The capture rate for a specific atomic shell $x$ is an incoherent sum over the neutrino partial waves $\kappa_\nu$~\cite{Bambynek1977,n6d8-cmcg}
\begin{equation}
    \lambda_{x} = n_x\frac{G_F^2 V_{ud}^2}{2\pi} E_{\nu,x}^2 \frac{1}{2J_i+1} \sum_{\kappa_\nu} |\mathcal{M}_{x\kappa_\nu}|^2 \mathcal{B}_x \,\mathcal{S}_{x}\,,
    \label{eq:EC_rate}
\end{equation}
where $G_F$ denotes the Fermi constant, $E_{\nu,x}$ the emitted neutrino energy, which depends on the $Q$-value of the reaction~\cite{FILIANIN2016407}, and \mbox{$V_{ud}=0.97367$} is the CKM matrix element~\cite{ParticleDataGroup:2024cfk}. Here, $n_x$ is the fractional occupation of the subshell, $J_i = 1/2$ is the nuclear angular momentum of the initial $^{123}\text{Te}$ state, and $\mathcal{B}_x$ and $\mathcal{S}_x$ account for the exchange and overlap corrections~\cite{Bambynek1977,Elliott:2023xkb,PhysRevLett.9.500,Vatai:1970ldf,PhysRev.131.1756,Bahcall:1963zza,BAHCALL1965267,Mougeot:2018whu,Sevestrean:2023qzm} and for shake-up and shake-off effects~\cite{Sevestrean:2023qzm}, respectively.\\
The transition amplitude $\mathcal{M}_{x}$\footnote{The amplitude depends on the neutrino partial wave $\kappa_\nu$. For simplicity, we leave this dependence as implicit.} is a radial overlap between the nuclear transition density $\TD(r)$ and a leptonic kernel $\mathcal K_{x}(r)$ which combines the bound-electron Dirac components, neutrino partial waves, and angular-momentum coefficients~\cite{SM},
\begin{equation}
\mathcal M_{x}=\int_0^\infty dr\,r^2\,\TD(r)\,\mathcal K_{x}(r).
\label{eq:amp}
\end{equation}
The transition density represents the radial profile of the matrix element of the involved 
operator between the initial and final nuclear states: it is a sum of products of proton and neutron orbitals weighted by configuration-mixing amplitudes. Unlike a probability density, it can therefore change sign. 

For second-forbidden unique transitions, all dominant kernels grow as $r^2$ close to the origin. The standard factorized treatment keeps only this term, $\mathcal K_x\simeq C_xr^2$, so that $\mathcal M_x\simeq C_x\mathcal I_0$, with a single nuclear moment
\begin{equation}
    \mathcal I_0=\int dr\,r^4\TD(r).
\end{equation}

The latter cancels in every ratio and only the atomic constants $C_x$ remain.

Using Dirac-Hartree-Fock-Slater (DHFS) bound-electron wave functions, obtained via the RADIAL package~\cite{radial}, the innermost-shell factorized ratios relative to the $K$ electron capture give
\begin{equation}
\begin{aligned}
(L_1/K)_{\rm fact}&=14.81, \\
(L_2/K)_{\rm fact}&=0.386,\\
(L_3/K)_{\rm fact}&=358,
\end{aligned}
\label{eq:standard}
\end{equation}

with electronic uncertainties below 1\%.
The derivation, conventions, and uncertainty sources are detailed in the SM~\cite{SM}.\\
In the companion experimental study, the CUORE collaboration reports the $^{123}\text{Te}$ capture ratios~\cite{CUORE:Te123},
\begin{equation}
\begin{aligned}
(L_1/K)_{\rm exp}&=14.4\pm0.8(\rm stat){}^{+6.0}_{-3.0}{}(\rm syst),\\
(L_2/K)_{\rm exp}&<0.50\quad (90\%~\mathrm{C.L.}),\\
(L_3/K)_{\rm exp}&<0.21\quad (90\%~\mathrm{C.L.}).
\end{aligned}
\label{eq:CUORE}
\end{equation}
The ${L_1}/K$ measurement and the ${L_2}/K$ upper limit are consistent with Eq.~\eqref{eq:standard}. By contrast, the expected $L_3$ line at $4.1$~keV would be about 24 times more intense than the $L_1$ line at $4.7$~keV, but CUORE finds no evidence for it.
No choice of the common nuclear strength can change a ratio in which it cancels: the observed ratios cannot be explained within the factorized approach, which calls for going beyond this approximation.

\begin{figure}[t]
\includegraphics[width=\columnwidth]{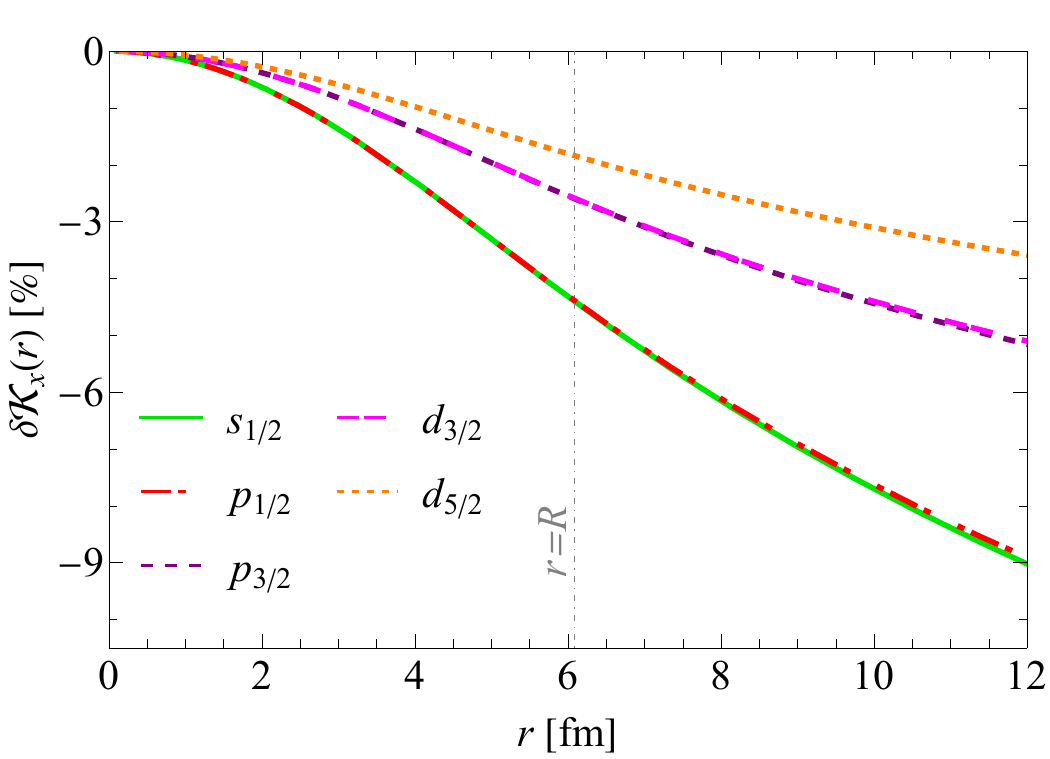}
    \caption{Relative deviation of the dominant leptonic kernels with respect to their small-$r$ reference for the various shells of $^{123}\mathrm{Te}$ as a function of the radial distance from the origin. The dot-dashed vertical line marks the nuclear radius $R$ of ${}^{123}\mathrm{Te}$.}
\label{fig:kernels}
\end{figure}

Across the nuclear volume, however, the kernels deviate from $C_xr^2$ by a few percent, 
\begin{equation}
\mathcal K_x(r)=C_xr^2[1+\delta\mathcal K_x(r)],
\end{equation}
as shown in Fig.~\ref{fig:kernels} through the relative variation $\delta\mathcal{K}_{x}(r)$. 
The departure from the $r^2$ asymptotic behavior of the leptonic kernels is nearly equal for all orbitals of the same type, since the dominant neutrino and leptonic channels are fixed and do not depend on the principal quantum number.
This is understood by considering the leading order in $r$ solution of the radial Dirac equation. Near the nuclear center, where the Coulomb potential can be approximated by its central value $V_0$, it gives a relative deviation $-p^2r^2/[2(2|\kappa|+1)]$~\cite{Martensson-Pendrill,BehrensBuhring1982}, with \mbox{$p^2=(E-V_0)^2-m_e^2$} the same for all shells and $|\kappa|=j+1/2$. The deviation therefore depends on the shell only through its electron total angular momentum $j$, not through its principal quantum number.\\

Although the size of the departure depends on the shell, its radial profile is approximately the same~\cite{SM}, so that
\begin{equation}
    \delta\mathcal K_x(r)\simeq \delta_x\mathcal Y(r),\label{eq:common_profile}
\end{equation}
where $\delta_x$ is the value of $\delta\mathcal K_x(r)$ evaluated at the nuclear radius $R=6.083(4)\,\rm fm$~\cite{Angeli:2013epw}.

The amplitudes then become \mbox{$\mathcal M_x\simeq C_x\left(\mathcal I_0+\delta_x\,\mathcal I_{\mathcal Y}\right)$} with a dependence on a second nuclear moment,
\begin{equation}
\mathcal I_{\mathcal Y}=\int dr\,r^4\TD(r)\,\mathcal Y(r).
\label{eq:twomoments}
\end{equation}

\paragraph{A sign change is required.---}
The relative importance of $\mathcal I_{\mathcal Y}$ to $\mathcal I_0$ will depend on the specific structure of the nuclear transition density.
For a transition density of definite sign, $\mathcal I_{\mathcal Y}$ and $\mathcal I_0$ are comparable and the $\delta_x$ term changes shell ratios by a few percent at most. 
In particular, within the dominant contribution, the ratio of the $L_3$ and $K$ amplitudes is an average of $q(r)=\mathcal K_{L_3}(r)/\mathcal K_K(r)$, weighted by $r^2\TD(r)\mathcal K_K(r)$. Since $q(r)$ varies by only about 4\% for $r<12$~fm, any density of definite sign gives $q_{\min}\le\mathcal M_{L_3}/\mathcal M_K\le q_{\max}$, and $L_3/K$ stays within about 10\% of its factorized value.
The situation is different when $\TD(r)$ has positive and negative lobes that nearly cancel in $\mathcal I_0$. The near-cancelling moment becomes sensitive to small differences in the weights.\\
The data from CUORE require the $L_3$ amplitude to be smaller than $\sqrt{\eta_{\max}}=\sqrt{(L_3/K)_{\rm exp}/(L_3/K)_{\rm fact}}\simeq2.4\%$ of the factorized value implied by the measured $K$ amplitude.
The density must therefore have positive and negative regions whose contributions cancel in the $L_3$ channel. The $K$ amplitude then survives only through the few-percent difference between the two kernels: to reproduce the measured $K$ rate, the positive and negative contributions must each be at least twenty times larger than the factorized amplitude, and they must cancel in $L_3$ to a few parts in $10^4$~\cite{SM}.
Strong cancellations in this transition were already found in early microscopic calculations~\cite{Bianchetti:1996jx};
what has not been considered is their interplay with the shell dependence of the leptonic kernels.

\paragraph{An approximate transfer rule.---}
By using equation~\eqref{eq:twomoments}, the CUORE bound on $L_3/K$ can be turned into a prediction independently of the specific transition density. The data fix the ratio $\mathcal I_{\mathcal Y}/\mathcal I_0$, and the capture ratios of all other shells follow from atomic quantities only~\cite{SM}
\begin{equation}
\frac{\lambda_x/\lambda_K}{(\lambda_x/\lambda_K)_{\rm fact}}\simeq
\left(\frac{\delta_{L_3}-\delta_x}{\delta_{L_3}-\delta_K}\right)^2,
\label{eq:transfer}
\end{equation}
up to corrections of order $\sqrt{\eta_{\max}}$. Three classes of shells emerge. Shells with $|\kappa|=1$ ($s_{1/2}$, $p_{1/2}$) keep their factorized ratios, in agreement with the measured $L_1/K$ and the $L_2/K$ limits; these ratios are therefore consistency checks rather than discriminating tests. Shells with $|\kappa|=2$ ($p_{3/2}$, $d_{3/2}$), such as the $M_3$,  are suppressed together with $L_3$. Shells with $|\kappa|=3$ ($d_{5/2}$), such as the $M_5$, are reduced by a factor of about five with respect to their factorized values. The resulting ratios are listed in Table~\ref{tab:ratios}. Departures from the common profile can be amplified by nuclear cancellations, so these estimates hold within the common-profile approximation of Eq.~\eqref{eq:common_profile}, which is least accurate (about 30\%) for the $d_{5/2}$ shells~\cite{SM}. 
The sharpest test does not require resolving atomic subshells. The total $M$-shell capture, dominated in the standard treatment by $M_3$, drops from $M/L_1=9.05$ to about $0.6$--$0.7$, more than an order of magnitude. The $M$-capture signals lie between 0.5 and 1~keV, within reach of low-threshold cryogenic detectors.

\begin{figure}[t]
    \centering
    \includegraphics[width=\linewidth]{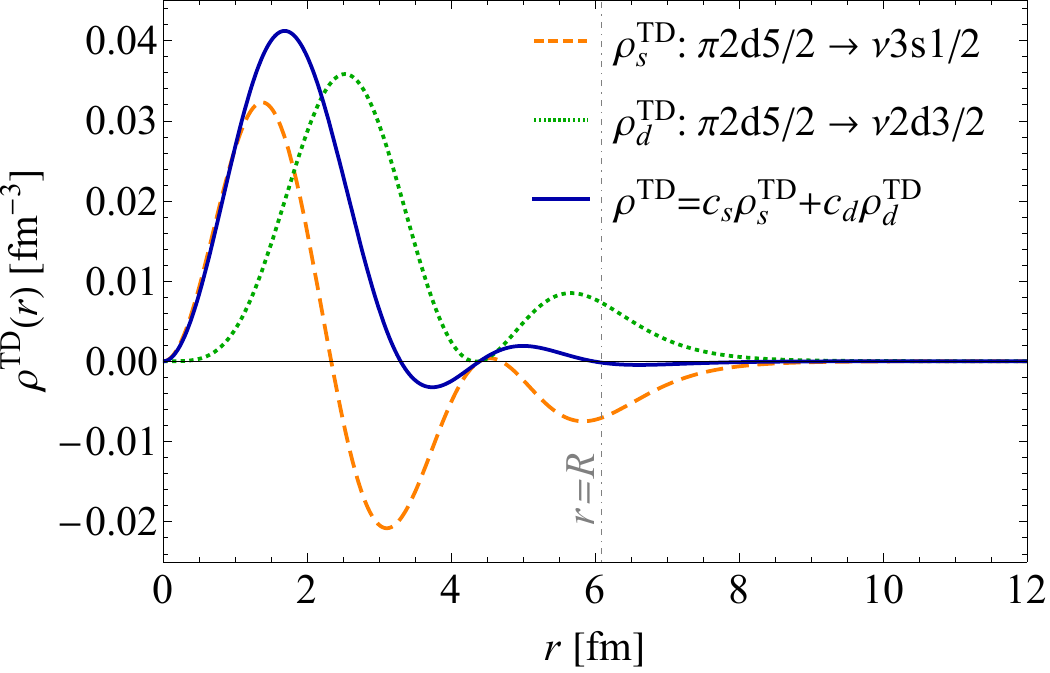}
    \caption{Valence transition density as in Eq.~\eqref{eq:ws} 
    and its two components $\TD_{s}$: $\pi2d_{5/2}\to\nu3s_{1/2}$ (dashed) and $\TD_{d}$: $\pi2d_{5/2}\to\nu2d_{3/2}$ (dotted), computed with the WS potential of Ref.~\cite{Schwierz2007} and $(g_A)_{\rm eff}=1$. The vertical line marks the nuclear radius $R$.}
    \label{fig:TDplot}
\end{figure}

\paragraph{A valence transition density.---}
To show that the required interference arises in a physically motivated nuclear space, we build $\TD(r)$ from Woods-Saxon (WS) orbitals~\cite{Schwierz2007}, guided by the interacting boson-fermion model (IBFM)~\cite{IachelloVanIsacker1991,Dellagiacoma1988,DellagiacomaIachello1989}. The ground state of $^{123}$Te is dominated by the neutron $3s_{1/2}$ orbital, with an admixture of $2d_{3/2}$, while that of $^{123}$Sb has large proton $1g_{7/2}$ and $2d_{5/2}$ components. 
The leading configuration, $\pi1g_{7/2}\to\nu3s_{1/2}$, cannot carry the 
charge-exchange spin-flip quadrupole 
operator~\cite{Bianchetti:1996jx}, because it would require two units of orbital angular momentum between $\ell=4$ and $\ell=0$. The $L=2$ density is thus a residue of subleading configurations, a situation in which strong cancellations are expected. 
This mechanism may be particularly relevant in highly forbidden transitions. By contrast, recent shell-model calculations for the allowed Gamow–Teller transition in $^{71}\mathrm{Ga}$ find transition densities without sizeable radial nodes and do not indicate a significant breakdown of factorization for this transition~\cite{Castillo:2026vbf}.
Following the IBFM transition operator, we retain $\pi2d_{5/2}\to\nu3s_{1/2}$ ($s$) and $\pi2d_{5/2}\to\nu2d_{3/2}$ ($d$),
\begin{equation}
\TD(r)=(g_A)_{\rm eff}\left[c_s\,\TD_s(r)+c_d\,\TD_d(r)\right],
\label{eq:ws}
\end{equation}
where $\TD_\alpha$ are products of proton and neutron WS radial wave functions. 
The ratio of the two coefficients $c_d/c_s$ is strictly constrained by the $L_3$ bound. To reproduce the measured partial half-life \mbox{$t^{\rm exp}_{1/2}(L_1)=(3.51\pm0.22\,(\text{stat})^{+0.32}_{-0.00}\,(\text{syst}))\times10^{18}$~yr~\cite{CUORE:Te123}}, the overall scale of these coefficients is of order one, $c_s\simeq0.88280$ and $c_d\simeq0.82965$ for $(g_A)_{\rm eff}=1$, and the resulting transition density, shown in Fig.~\ref{fig:TDplot}, has the required sign change.  
All other shell ratios are then predictions, independent of $(g_A)_{\rm eff}$.
In particular, the ${L_2}/K$ is used neither to fix the coefficients nor the normalization, and the result, reported in Table~\ref{tab:ratios}, is consistent with the experimental limit by CUORE~\cite{CUORE:Te123}. The suppression of the $L_3$, $M_3$, $N_3$ and $O_3$ branches also affects the total EC half-life: the WS realization gives $t_{1/2}^{\rm EC}\simeq1.89\times10^{18}$~yr, a factor $\simeq20$ longer than the factorized estimate, because of the strong cancellation of the dominant $L_3$ contribution, the total half-life is dominated by the $L_1$ shell. \\
The predicted ratios, listed in Table~\ref{tab:ratios}, are consistent with the transfer estimates of Eq.~\eqref{eq:transfer}, within the accuracy of the common-profile approximation. A second WS parametrization~\cite{BohrMottelson1969} gives the same ratios after refitting~\cite{SM}.\\
This semi-microscopic realization illustrates how strong cancellations can arise within a physically motivated valence space. 
The measured half-life is reproduced with coefficients of order unity. The two valence contributions compensate almost completely, each alone making the decay about $5\times10^5$ times faster than observed. The suppression of $L_3$ and the strong hindrance of the transition thus have the same origin.
However, reproducing the observed suppression requires the ratio $c_d/c_s$ to be constrained at the level of a few parts in $10^5$, beyond the reliable predictive accuracy of present nuclear-structure calculations for this strongly hindered transition.

\begin{table}[t]
\centering\small
\setlength{\tabcolsep}{4pt}
\caption{Capture ratios relative to the $K$ shell: CUORE~\cite{CUORE:Te123}, factorized (fact), transfer rule~\eqref{eq:transfer}, and the valence WS transition density of Fig.~\ref{fig:TDplot}. Experimental upper bounds are given at $90\%\,\rm C.L.$
}
\label{tab:ratios}
\begin{tabular}{l c c c c}
\toprule
Shell $x$  & $(X/K)_{\text{exp}}$ & $(X/K)_{\text{fact}}$ & Transfer rule & WS \\
\midrule
$L_1$  & $14.4 \pm 0.8  ^{+ 6.0}_{-3.0}$ & $14.81$ & $15.05$ & $15.08$ \\
$L_2$  & $<$0.50 & $0.386$ & $0.382$ & $0.371$ \\
$L_3$ & $<$0.21 & $358$ & constraint & constraint \\
$M_3$ & & $104$ & $<0.07$ & $<10^{-3}$ \\
$M_5$ & & $24.66$ & $5.11$ & $4.00$ \\
\bottomrule
\end{tabular}
\end{table}

\paragraph{Outlook.---}
The shell dependence of the exact leptonic kernels provides a route to test factorization and to constrain the radial structure of a forbidden-transition density. 
When the leading radial moment of the transition density nearly cancels, the small, shell-dependent distortion of bound electrons inside the nucleus controls which shells capture and which do not.
The CUORE observation for $^{123}$Te demands an almost complete cancellation of the dominant $L_3$ amplitude.
We show that moving beyond factorization offers a viable explanation of this unexpected suppression, unexplainable within conventional calculations, and enables us to infer a correlated suppression in the outer shells, most clearly in the total $M$-shell capture. 
Shell-resolved measurements of other forbidden electron-capture branches would therefore probe the radial structure of weak transition densities, which is otherwise inaccessible. They would also assess whether the observed vanishing of the $L_3$ line is an accidental result or it has more general implications.

\begin{acknowledgments}
    \paragraph{Acknowledgments.---} The authors are grateful to the CUORE collaboration for the coordinated effort.
    O. Ni\c{t}escu acknowledges support from the Institute of Atomic Physics through the CERN/ISOLDE grant, and from the Romanian National Authority for Research through the Nucleu Project No. PN 23 21 01 02. 
    
    \end{acknowledgments}

\nocite{Barea2015}
\bibliography{refNEW}

\begin{thebibliography}{40}%
\makeatletter
\providecommand \@ifxundefined [1]{%
 \@ifx{#1\undefined}
}%
\providecommand \@ifnum [1]{%
 \ifnum #1\expandafter \@firstoftwo
 \else \expandafter \@secondoftwo
 \fi
}%
\providecommand \@ifx [1]{%
 \ifx #1\expandafter \@firstoftwo
 \else \expandafter \@secondoftwo
 \fi
}%
\providecommand \natexlab [1]{#1}%
\providecommand \enquote  [1]{``#1''}%
\providecommand \bibnamefont  [1]{#1}%
\providecommand \bibfnamefont [1]{#1}%
\providecommand \citenamefont [1]{#1}%
\providecommand \href@noop [0]{\@secondoftwo}%
\providecommand \href [0]{\begingroup \@sanitize@url \@href}%
\providecommand \@href[1]{\@@startlink{#1}\@@href}%
\providecommand \@@href[1]{\endgroup#1\@@endlink}%
\providecommand \@sanitize@url [0]{\catcode `\\12\catcode `\$12\catcode `\&12\catcode `\#12\catcode `\^12\catcode `\_12\catcode `\%12\relax}%
\providecommand \@@startlink[1]{}%
\providecommand \@@endlink[0]{}%
\providecommand \url  [0]{\begingroup\@sanitize@url \@url }%
\providecommand \@url [1]{\endgroup\@href {#1}{\urlprefix }}%
\providecommand \urlprefix  [0]{URL }%
\providecommand \Eprint [0]{\href }%
\providecommand \doibase [0]{https://doi.org/}%
\providecommand \selectlanguage [0]{\@gobble}%
\providecommand \bibinfo  [0]{\@secondoftwo}%
\providecommand \bibfield  [0]{\@secondoftwo}%
\providecommand \translation [1]{[#1]}%
\providecommand \BibitemOpen [0]{}%
\providecommand \bibitemStop [0]{}%
\providecommand \bibitemNoStop [0]{.\EOS\space}%
\providecommand \EOS [0]{\spacefactor3000\relax}%
\providecommand \BibitemShut  [1]{\csname bibitem#1\endcsname}%
\let\auto@bib@innerbib\@empty
%</preamble>
\bibitem [{\citenamefont {Gorchtein}\ and\ \citenamefont {Seng}(2024)}]{Gorchtein:2023naa}%
  \BibitemOpen
  \bibfield  {author} {\bibinfo {author} {\bibfnamefont {M.}~\bibnamefont {Gorchtein}}\ and\ \bibinfo {author} {\bibfnamefont {C.~Y.}\ \bibnamefont {Seng}},\ }\href {https://doi.org/10.1146/annurev-nucl-102622-020726} {\bibfield  {journal} {\bibinfo  {journal} {Ann. Rev. Nucl. Part. Sci.}\ }\textbf {\bibinfo {volume} {74}},\ \bibinfo {pages} {23} (\bibinfo {year} {2024})},\ \Eprint {https://arxiv.org/abs/2311.00044} {arXiv:2311.00044 [nucl-th]} \BibitemShut {NoStop}%
\bibitem [{\citenamefont {Bahcall}(1997)}]{PhysRevC.56.3391}%
  \BibitemOpen
  \bibfield  {author} {\bibinfo {author} {\bibfnamefont {J.~N.}\ \bibnamefont {Bahcall}},\ }\href {https://doi.org/10.1103/PhysRevC.56.3391} {\bibfield  {journal} {\bibinfo  {journal} {Phys. Rev. C}\ }\textbf {\bibinfo {volume} {56}},\ \bibinfo {pages} {3391} (\bibinfo {year} {1997})}\BibitemShut {NoStop}%
\bibitem [{\citenamefont {Agostini}\ \emph {et~al.}(2023)\citenamefont {Agostini}, \citenamefont {Benato}, \citenamefont {Detwiler}, \citenamefont {Men{\'e}ndez},\ and\ \citenamefont {Vissani}}]{RevModPhys.95.025002}%
  \BibitemOpen
  \bibfield  {author} {\bibinfo {author} {\bibfnamefont {M.}~\bibnamefont {Agostini}}, \bibinfo {author} {\bibfnamefont {G.}~\bibnamefont {Benato}}, \bibinfo {author} {\bibfnamefont {J.~A.}\ \bibnamefont {Detwiler}}, \bibinfo {author} {\bibfnamefont {J.}~\bibnamefont {Men{\'e}ndez}},\ and\ \bibinfo {author} {\bibfnamefont {F.}~\bibnamefont {Vissani}},\ }\href {https://doi.org/10.1103/RevModPhys.95.025002} {\bibfield  {journal} {\bibinfo  {journal} {Rev. Mod. Phys.}\ }\textbf {\bibinfo {volume} {95}},\ \bibinfo {pages} {025002} (\bibinfo {year} {2023})}\BibitemShut {NoStop}%
\bibitem [{\citenamefont {Bambynek}\ \emph {et~al.}(1977)\citenamefont {Bambynek}, \citenamefont {Behrens}, \citenamefont {Chen}, \citenamefont {Crasemann}, \citenamefont {Fitzpatrick}, \citenamefont {Ledingham}, \citenamefont {Genz}, \citenamefont {Mutterer},\ and\ \citenamefont {Intemann}}]{Bambynek1977}%
  \BibitemOpen
  \bibfield  {author} {\bibinfo {author} {\bibfnamefont {W.}~\bibnamefont {Bambynek}}, \bibinfo {author} {\bibfnamefont {H.}~\bibnamefont {Behrens}}, \bibinfo {author} {\bibfnamefont {M.~H.}\ \bibnamefont {Chen}}, \bibinfo {author} {\bibfnamefont {B.}~\bibnamefont {Crasemann}}, \bibinfo {author} {\bibfnamefont {M.~L.}\ \bibnamefont {Fitzpatrick}}, \bibinfo {author} {\bibfnamefont {K.~W.~D.}\ \bibnamefont {Ledingham}}, \bibinfo {author} {\bibfnamefont {H.}~\bibnamefont {Genz}}, \bibinfo {author} {\bibfnamefont {M.}~\bibnamefont {Mutterer}},\ and\ \bibinfo {author} {\bibfnamefont {R.~L.}\ \bibnamefont {Intemann}},\ }\href {https://doi.org/10.1103/RevModPhys.49.77} {\bibfield  {journal} {\bibinfo  {journal} {Rev. Mod. Phys.}\ }\textbf {\bibinfo {volume} {49}},\ \bibinfo {pages} {77} (\bibinfo {year} {1977})}\BibitemShut {NoStop}%
\bibitem [{\citenamefont {Cadeddu}\ \emph {et~al.}(2026{\natexlab{a}})\citenamefont {Cadeddu}, \citenamefont {Cargioli}, \citenamefont {Dordei}, \citenamefont {Ferro}, \citenamefont {Giunti},\ and\ \citenamefont {Pitzalis}}]{Cadeddu2025}%
  \BibitemOpen
  \bibfield  {author} {\bibinfo {author} {\bibfnamefont {M.}~\bibnamefont {Cadeddu}}, \bibinfo {author} {\bibfnamefont {N.}~\bibnamefont {Cargioli}}, \bibinfo {author} {\bibfnamefont {F.}~\bibnamefont {Dordei}}, \bibinfo {author} {\bibfnamefont {L.}~\bibnamefont {Ferro}}, \bibinfo {author} {\bibfnamefont {C.}~\bibnamefont {Giunti}},\ and\ \bibinfo {author} {\bibfnamefont {M.}~\bibnamefont {Pitzalis}},\ }\href {https://doi.org/10.1103/5pvf-mcr1} {\bibfield  {journal} {\bibinfo  {journal} {Phys. Rev. Lett.}\ }\textbf {\bibinfo {volume} {137}},\ \bibinfo {pages} {131805} (\bibinfo {year} {2026}{\natexlab{a}})}\BibitemShut {NoStop}%
\bibitem [{\citenamefont {Elliott}\ \emph {et~al.}(2023)\citenamefont {Elliott}, \citenamefont {Gavrin}, \citenamefont {Haxton}, \citenamefont {Ibragimova},\ and\ \citenamefont {Rule}}]{Elliott:2023xkb}%
  \BibitemOpen
  \bibfield  {author} {\bibinfo {author} {\bibfnamefont {S.~R.}\ \bibnamefont {Elliott}}, \bibinfo {author} {\bibfnamefont {V.~N.}\ \bibnamefont {Gavrin}}, \bibinfo {author} {\bibfnamefont {W.~C.}\ \bibnamefont {Haxton}}, \bibinfo {author} {\bibfnamefont {T.~V.}\ \bibnamefont {Ibragimova}},\ and\ \bibinfo {author} {\bibfnamefont {E.~J.}\ \bibnamefont {Rule}},\ }\href {https://doi.org/10.1103/PhysRevC.108.035502} {\bibfield  {journal} {\bibinfo  {journal} {Phys. Rev. C}\ }\textbf {\bibinfo {volume} {108}},\ \bibinfo {pages} {035502} (\bibinfo {year} {2023})},\ \Eprint {https://arxiv.org/abs/2303.13623} {arXiv:2303.13623 [nucl-th]} \BibitemShut {NoStop}%
\bibitem [{\citenamefont {Giunti}\ and\ \citenamefont {Laveder}(2011)}]{Giunti:2010zu}%
  \BibitemOpen
  \bibfield  {author} {\bibinfo {author} {\bibfnamefont {C.}~\bibnamefont {Giunti}}\ and\ \bibinfo {author} {\bibfnamefont {M.}~\bibnamefont {Laveder}},\ }\href {https://doi.org/10.1103/PhysRevC.83.065504} {\bibfield  {journal} {\bibinfo  {journal} {Phys. Rev. C}\ }\textbf {\bibinfo {volume} {83}},\ \bibinfo {pages} {065504} (\bibinfo {year} {2011})},\ \Eprint {https://arxiv.org/abs/1006.3244} {arXiv:1006.3244 [hep-ph]} \BibitemShut {NoStop}%
\bibitem [{\citenamefont {Hampel}\ \emph {et~al.}(1999)\citenamefont {Hampel} \emph {et~al.}}]{1999127}%
  \BibitemOpen
  \bibfield  {author} {\bibinfo {author} {\bibfnamefont {W.}~\bibnamefont {Hampel}} \emph {et~al.},\ }\href {https://doi.org/https://doi.org/10.1016/S0370-2693(98)01579-2} {\bibfield  {journal} {\bibinfo  {journal} {Physics Letters B}\ }\textbf {\bibinfo {volume} {447}},\ \bibinfo {pages} {127} (\bibinfo {year} {1999})}\BibitemShut {NoStop}%
\bibitem [{\citenamefont {Abdurashitov}\ \emph {et~al.}(2009)\citenamefont {Abdurashitov} \emph {et~al.}}]{SAGE:2009eeu}%
  \BibitemOpen
  \bibfield  {author} {\bibinfo {author} {\bibfnamefont {J.~N.}\ \bibnamefont {Abdurashitov}} \emph {et~al.} (\bibinfo {collaboration} {SAGE}),\ }\href {https://doi.org/10.1103/PhysRevC.80.015807} {\bibfield  {journal} {\bibinfo  {journal} {Phys. Rev. C}\ }\textbf {\bibinfo {volume} {80}},\ \bibinfo {pages} {015807} (\bibinfo {year} {2009})},\ \Eprint {https://arxiv.org/abs/0901.2200} {arXiv:0901.2200 [nucl-ex]} \BibitemShut {NoStop}%
\bibitem [{\citenamefont {Barinov}\ \emph {et~al.}(2022)\citenamefont {Barinov} \emph {et~al.}}]{PhysRevC.105.065502}%
  \BibitemOpen
  \bibfield  {author} {\bibinfo {author} {\bibfnamefont {V.~V.}\ \bibnamefont {Barinov}} \emph {et~al.},\ }\href {https://doi.org/10.1103/PhysRevC.105.065502} {\bibfield  {journal} {\bibinfo  {journal} {Phys. Rev. C}\ }\textbf {\bibinfo {volume} {105}},\ \bibinfo {pages} {065502} (\bibinfo {year} {2022})}\BibitemShut {NoStop}%
\bibitem [{\citenamefont {Cadeddu}\ \emph {et~al.}(2026{\natexlab{b}})\citenamefont {Cadeddu}, \citenamefont {Cargioli}, \citenamefont {Carotenuto}, \citenamefont {Dordei}, \citenamefont {Ferro},\ and\ \citenamefont {Giunti}}]{Cadeddu:2025pue}%
  \BibitemOpen
  \bibfield  {author} {\bibinfo {author} {\bibfnamefont {M.}~\bibnamefont {Cadeddu}}, \bibinfo {author} {\bibfnamefont {N.}~\bibnamefont {Cargioli}}, \bibinfo {author} {\bibfnamefont {G.}~\bibnamefont {Carotenuto}}, \bibinfo {author} {\bibfnamefont {F.}~\bibnamefont {Dordei}}, \bibinfo {author} {\bibfnamefont {L.}~\bibnamefont {Ferro}},\ and\ \bibinfo {author} {\bibfnamefont {C.}~\bibnamefont {Giunti}},\ }\href {https://doi.org/10.1103/pz8g-zz1b} {\bibfield  {journal} {\bibinfo  {journal} {Phys. Rev. D}\ }\textbf {\bibinfo {volume} {113}},\ \bibinfo {pages} {033006} (\bibinfo {year} {2026}{\natexlab{b}})},\ \Eprint {https://arxiv.org/abs/2507.13103} {arXiv:2507.13103 [hep-ph]} \BibitemShut {NoStop}%
\bibitem [{\citenamefont {Seng}\ and\ \citenamefont {Gorchtein}(2024)}]{Seng:2023cgl}%
  \BibitemOpen
  \bibfield  {author} {\bibinfo {author} {\bibfnamefont {C.-Y.}\ \bibnamefont {Seng}}\ and\ \bibinfo {author} {\bibfnamefont {M.}~\bibnamefont {Gorchtein}},\ }\href {https://doi.org/10.1103/PhysRevC.109.045501} {\bibfield  {journal} {\bibinfo  {journal} {Phys. Rev. C}\ }\textbf {\bibinfo {volume} {109}},\ \bibinfo {pages} {045501} (\bibinfo {year} {2024})},\ \Eprint {https://arxiv.org/abs/2309.16893} {arXiv:2309.16893 [nucl-th]} \BibitemShut {NoStop}%
\bibitem [{\citenamefont {Cadeddu}\ \emph {et~al.}(2026{\natexlab{c}})\citenamefont {Cadeddu}, \citenamefont {Cargioli}, \citenamefont {Cau}, \citenamefont {Dordei},\ and\ \citenamefont {Ferro}}]{Cadeddu:2026apw}%
  \BibitemOpen
  \bibfield  {author} {\bibinfo {author} {\bibfnamefont {M.}~\bibnamefont {Cadeddu}}, \bibinfo {author} {\bibfnamefont {N.}~\bibnamefont {Cargioli}}, \bibinfo {author} {\bibfnamefont {M.}~\bibnamefont {Cau}}, \bibinfo {author} {\bibfnamefont {F.}~\bibnamefont {Dordei}},\ and\ \bibinfo {author} {\bibfnamefont {L.}~\bibnamefont {Ferro}},\ }\href {https://www.mdpi.com/2218-2004/14/12/95} {\bibfield  {journal} {\bibinfo  {journal} {Atoms}\ }\textbf {\bibinfo {volume} {14}} (\bibinfo {year} {2026}{\natexlab{c}})},\ \Eprint {https://arxiv.org/abs/2608.00120} {arXiv:2608.00120 [hep-ph]} \BibitemShut {NoStop}%
\bibitem [{\citenamefont {Alessandrello}\ \emph {et~al.}(2003)\citenamefont {Alessandrello} \emph {et~al.}}]{Alessandrello:2002ag}%
  \BibitemOpen
  \bibfield  {author} {\bibinfo {author} {\bibfnamefont {A.}~\bibnamefont {Alessandrello}} \emph {et~al.},\ }\href {https://doi.org/10.1103/PhysRevC.67.014323} {\bibfield  {journal} {\bibinfo  {journal} {Phys. Rev. C}\ }\textbf {\bibinfo {volume} {67}},\ \bibinfo {pages} {014323} (\bibinfo {year} {2003})},\ \Eprint {https://arxiv.org/abs/hep-ex/0211015} {arXiv:hep-ex/0211015} \BibitemShut {NoStop}%
\bibitem [{\citenamefont {Bianchetti}\ \emph {et~al.}(1997)\citenamefont {Bianchetti}, \citenamefont {Quaglia}, \citenamefont {Col{\`o}}, \citenamefont {Pizzochero}, \citenamefont {Broglia},\ and\ \citenamefont {Bortignon}}]{Bianchetti:1996jx}%
  \BibitemOpen
  \bibfield  {author} {\bibinfo {author} {\bibfnamefont {M.}~\bibnamefont {Bianchetti}}, \bibinfo {author} {\bibfnamefont {M.~R.}\ \bibnamefont {Quaglia}}, \bibinfo {author} {\bibfnamefont {G.}~\bibnamefont {Col{\`o}}}, \bibinfo {author} {\bibfnamefont {P.~M.}\ \bibnamefont {Pizzochero}}, \bibinfo {author} {\bibfnamefont {R.~A.}\ \bibnamefont {Broglia}},\ and\ \bibinfo {author} {\bibfnamefont {P.~F.}\ \bibnamefont {Bortignon}},\ }\href {https://doi.org/10.1103/PhysRevC.56.R1675} {\bibfield  {journal} {\bibinfo  {journal} {Phys. Rev. C}\ }\textbf {\bibinfo {volume} {56}},\ \bibinfo {pages} {R1675(R)} (\bibinfo {year} {1997})}\BibitemShut {NoStop}%
\bibitem [{\citenamefont {Civitarese}\ and\ \citenamefont {Suhonen}(2001)}]{PhysRevC.64.064312}%
  \BibitemOpen
  \bibfield  {author} {\bibinfo {author} {\bibfnamefont {O.}~\bibnamefont {Civitarese}}\ and\ \bibinfo {author} {\bibfnamefont {J.}~\bibnamefont {Suhonen}},\ }\href {https://doi.org/10.1103/PhysRevC.64.064312} {\bibfield  {journal} {\bibinfo  {journal} {Phys. Rev. C}\ }\textbf {\bibinfo {volume} {64}},\ \bibinfo {pages} {064312} (\bibinfo {year} {2001})}\BibitemShut {NoStop}%
\bibitem [{\citenamefont {Adams}\ \emph {et~al.}(2026)\citenamefont {Adams} \emph {et~al.}}]{CUORE:Te123}%
  \BibitemOpen
  \bibfield  {author} {\bibinfo {author} {\bibfnamefont {D.~Q.}\ \bibnamefont {Adams}} \emph {et~al.} (\bibinfo {collaboration} {CUORE}),\ }\href@noop {} {\bibinfo {title} {{First Observation of $^{123}$Te L1-Shell and K-Shell Electron Capture}}} (\bibinfo {year} {2026}),\ \Eprint {https://arxiv.org/abs/2612.07411} {arXiv:2612.07411 [nucl-ex]} \BibitemShut {NoStop}%
\bibitem [{\citenamefont {Behrens}\ and\ \citenamefont {B\"uhring}(1982)}]{BehrensBuhring1982}%
  \BibitemOpen
  \bibfield  {author} {\bibinfo {author} {\bibfnamefont {H.}~\bibnamefont {Behrens}}\ and\ \bibinfo {author} {\bibfnamefont {W.}~\bibnamefont {B\"uhring}},\ }\href@noop {} {\emph {\bibinfo {title} {Electron Radial Wave Functions and Nuclear Beta-Decay}}}\ (\bibinfo  {publisher} {Clarendon Press},\ \bibinfo {address} {Oxford},\ \bibinfo {year} {1982})\BibitemShut {NoStop}%
\bibitem [{\citenamefont {Horiuchi}\ \emph {et~al.}(2023)\citenamefont {Horiuchi}, \citenamefont {Sato}, \citenamefont {Uesaka},\ and\ \citenamefont {Yoshida}}]{Horiuchi2023}%
  \BibitemOpen
  \bibfield  {author} {\bibinfo {author} {\bibfnamefont {W.}~\bibnamefont {Horiuchi}}, \bibinfo {author} {\bibfnamefont {T.}~\bibnamefont {Sato}}, \bibinfo {author} {\bibfnamefont {Y.}~\bibnamefont {Uesaka}},\ and\ \bibinfo {author} {\bibfnamefont {K.}~\bibnamefont {Yoshida}},\ }\href {https://doi.org/10.1093/ptep/ptad089} {\bibfield  {journal} {\bibinfo  {journal} {PTEP}\ }\textbf {\bibinfo {volume} {2023}},\ \bibinfo {pages} {073D02} (\bibinfo {year} {2023})},\ \Eprint {https://arxiv.org/abs/2303.08332} {arXiv:2303.08332 [nucl-th]} \BibitemShut {NoStop}%
\bibitem [{\citenamefont {Ravli\ifmmode~\acute{c}\else \'{c}\fi{}}\ \emph {et~al.}(2025)\citenamefont {Ravli\ifmmode~\acute{c}\else \'{c}\fi{}}, \citenamefont {Schwerdtfeger},\ and\ \citenamefont {Nazarewicz}}]{n6d8-cmcg}%
  \BibitemOpen
  \bibfield  {author} {\bibinfo {author} {\bibfnamefont {A.}~\bibnamefont {Ravli\ifmmode~\acute{c}\else \'{c}\fi{}}}, \bibinfo {author} {\bibfnamefont {P.}~\bibnamefont {Schwerdtfeger}},\ and\ \bibinfo {author} {\bibfnamefont {W.}~\bibnamefont {Nazarewicz}},\ }\href {https://doi.org/10.1103/n6d8-cmcg} {\bibfield  {journal} {\bibinfo  {journal} {Phys. Rev. C}\ }\textbf {\bibinfo {volume} {111}},\ \bibinfo {pages} {064323} (\bibinfo {year} {2025})}\BibitemShut {NoStop}%
\bibitem [{\citenamefont {Filianin}\ \emph {et~al.}(2016)\citenamefont {Filianin}, \citenamefont {Schmidt}, \citenamefont {Blaum}, \citenamefont {Block}, \citenamefont {Eliseev}, \citenamefont {Giacoppo}, \citenamefont {Goncharov}, \citenamefont {Lautenschlaeger}, \citenamefont {Novikov},\ and\ \citenamefont {Takahashi}}]{FILIANIN2016407}%
  \BibitemOpen
  \bibfield  {author} {\bibinfo {author} {\bibfnamefont {P.}~\bibnamefont {Filianin}}, \bibinfo {author} {\bibfnamefont {S.}~\bibnamefont {Schmidt}}, \bibinfo {author} {\bibfnamefont {K.}~\bibnamefont {Blaum}}, \bibinfo {author} {\bibfnamefont {M.}~\bibnamefont {Block}}, \bibinfo {author} {\bibfnamefont {S.}~\bibnamefont {Eliseev}}, \bibinfo {author} {\bibfnamefont {F.}~\bibnamefont {Giacoppo}}, \bibinfo {author} {\bibfnamefont {M.}~\bibnamefont {Goncharov}}, \bibinfo {author} {\bibfnamefont {F.}~\bibnamefont {Lautenschlaeger}}, \bibinfo {author} {\bibfnamefont {Y.}~\bibnamefont {Novikov}},\ and\ \bibinfo {author} {\bibfnamefont {K.}~\bibnamefont {Takahashi}},\ }\href {https://doi.org/https://doi.org/10.1016/j.physletb.2016.04.059} {\bibfield  {journal} {\bibinfo  {journal} {Physics Letters B}\ }\textbf {\bibinfo {volume} {758}},\ \bibinfo {pages} {407} (\bibinfo {year} {2016})}\BibitemShut {NoStop}%
\bibitem [{\citenamefont {Navas}\ \emph {et~al.}(2024)\citenamefont {Navas} \emph {et~al.}}]{ParticleDataGroup:2024cfk}%
  \BibitemOpen
  \bibfield  {author} {\bibinfo {author} {\bibfnamefont {S.}~\bibnamefont {Navas}} \emph {et~al.} (\bibinfo {collaboration} {Particle Data Group}),\ }\href {https://doi.org/10.1103/PhysRevD.110.030001} {\bibfield  {journal} {\bibinfo  {journal} {Phys. Rev. D}\ }\textbf {\bibinfo {volume} {110}},\ \bibinfo {pages} {030001} (\bibinfo {year} {2024})}\BibitemShut {NoStop}%
\bibitem [{\citenamefont {Bahcall}(1962)}]{PhysRevLett.9.500}%
  \BibitemOpen
  \bibfield  {author} {\bibinfo {author} {\bibfnamefont {J.~N.}\ \bibnamefont {Bahcall}},\ }\href {https://doi.org/10.1103/PhysRevLett.9.500} {\bibfield  {journal} {\bibinfo  {journal} {Phys. Rev. Lett.}\ }\textbf {\bibinfo {volume} {9}},\ \bibinfo {pages} {500} (\bibinfo {year} {1962})}\BibitemShut {NoStop}%
\bibitem [{\citenamefont {Vatai}(1970)}]{Vatai:1970ldf}%
  \BibitemOpen
  \bibfield  {author} {\bibinfo {author} {\bibfnamefont {E.}~\bibnamefont {Vatai}},\ }\href {https://doi.org/10.1016/0375-9474(70)90250-2} {\bibfield  {journal} {\bibinfo  {journal} {Nucl. Phys. A}\ }\textbf {\bibinfo {volume} {156}},\ \bibinfo {pages} {541} (\bibinfo {year} {1970})}\BibitemShut {NoStop}%
\bibitem [{\citenamefont {Bahcall}(1963{\natexlab{a}})}]{PhysRev.131.1756}%
  \BibitemOpen
  \bibfield  {author} {\bibinfo {author} {\bibfnamefont {J.~N.}\ \bibnamefont {Bahcall}},\ }\href {https://doi.org/10.1103/PhysRev.131.1756} {\bibfield  {journal} {\bibinfo  {journal} {Phys. Rev.}\ }\textbf {\bibinfo {volume} {131}},\ \bibinfo {pages} {1756} (\bibinfo {year} {1963}{\natexlab{a}})}\BibitemShut {NoStop}%
\bibitem [{\citenamefont {Bahcall}(1963{\natexlab{b}})}]{Bahcall:1963zza}%
  \BibitemOpen
  \bibfield  {author} {\bibinfo {author} {\bibfnamefont {J.~N.}\ \bibnamefont {Bahcall}},\ }\href {https://doi.org/10.1103/PhysRev.132.362} {\bibfield  {journal} {\bibinfo  {journal} {Phys. Rev.}\ }\textbf {\bibinfo {volume} {132}},\ \bibinfo {pages} {362} (\bibinfo {year} {1963}{\natexlab{b}})}\BibitemShut {NoStop}%
\bibitem [{\citenamefont {Bahcall}(1965)}]{BAHCALL1965267}%
  \BibitemOpen
  \bibfield  {author} {\bibinfo {author} {\bibfnamefont {J.~N.}\ \bibnamefont {Bahcall}},\ }\href {https://doi.org/https://doi.org/10.1016/0029-5582(65)90717-0} {\bibfield  {journal} {\bibinfo  {journal} {Nuclear Physics}\ }\textbf {\bibinfo {volume} {71}},\ \bibinfo {pages} {267} (\bibinfo {year} {1965})}\BibitemShut {NoStop}%
\bibitem [{\citenamefont {Mougeot}(2018)}]{Mougeot:2018whu}%
  \BibitemOpen
  \bibfield  {author} {\bibinfo {author} {\bibfnamefont {X.}~\bibnamefont {Mougeot}},\ }\href {https://doi.org/10.1016/j.apradiso.2017.07.027} {\bibfield  {journal} {\bibinfo  {journal} {Appl. Radiat. Isot.}\ }\textbf {\bibinfo {volume} {134}},\ \bibinfo {pages} {225} (\bibinfo {year} {2018})}\BibitemShut {NoStop}%
\bibitem [{\citenamefont {Sevestrean}\ \emph {et~al.}(2023)\citenamefont {Sevestrean}, \citenamefont {Ni{\c{t}}escu}, \citenamefont {Ghinescu},\ and\ \citenamefont {Stoica}}]{Sevestrean:2023qzm}%
  \BibitemOpen
  \bibfield  {author} {\bibinfo {author} {\bibfnamefont {V.~A.}\ \bibnamefont {Sevestrean}}, \bibinfo {author} {\bibfnamefont {O.}~\bibnamefont {Ni{\c{t}}escu}}, \bibinfo {author} {\bibfnamefont {S.}~\bibnamefont {Ghinescu}},\ and\ \bibinfo {author} {\bibfnamefont {S.}~\bibnamefont {Stoica}},\ }\href {https://doi.org/10.1103/PhysRevA.108.012810} {\bibfield  {journal} {\bibinfo  {journal} {Phys. Rev. A}\ }\textbf {\bibinfo {volume} {108}},\ \bibinfo {pages} {012810} (\bibinfo {year} {2023})},\ \Eprint {https://arxiv.org/abs/2304.10373} {arXiv:2304.10373 [nucl-th]} \BibitemShut {NoStop}%
\bibitem [{SM()}]{SM}%
  \BibitemOpen
  \href@noop {} {}\bibinfo {note} {See Supplemental Material at [URL will be inserted by publisher] for the rate formulas and atomic inputs, the leptonic kernels, the derivation of the sign-change bound and of the transfer rule, the full table of shell ratios, and the Woods--Saxon transition densities}\BibitemShut {NoStop}%
\bibitem [{\citenamefont {Salvat}\ and\ \citenamefont {Fernández-Varea}(2019)}]{radial}%
  \BibitemOpen
  \bibfield  {author} {\bibinfo {author} {\bibfnamefont {F.}~\bibnamefont {Salvat}}\ and\ \bibinfo {author} {\bibfnamefont {J.~M.}\ \bibnamefont {Fernández-Varea}},\ }\href {https://doi.org/https://doi.org/10.1016/j.cpc.2019.02.011} {\bibfield  {journal} {\bibinfo  {journal} {Computer Physics Communications}\ }\textbf {\bibinfo {volume} {240}},\ \bibinfo {pages} {165} (\bibinfo {year} {2019})}\BibitemShut {NoStop}%
\bibitem [{\citenamefont {M\r{a}rtensson-Pendrill}\ and\ \citenamefont {Gustavsson}(2003)}]{Martensson-Pendrill}%
  \BibitemOpen
  \bibfield  {author} {\bibinfo {author} {\bibfnamefont {A.-M.}\ \bibnamefont {M\r{a}rtensson-Pendrill}}\ and\ \bibinfo {author} {\bibfnamefont {M.-G.-H.}\ \bibnamefont {Gustavsson}},\ }\href {https://physics.gu.se/~f3aamp/tl.pdf} {\emph {\bibinfo {title} {The atomic nucleus}}},\ Handbook of Molecular Physics and Quantum Chemistry\ (\bibinfo  {publisher} {John Wiley \& Sons, Ltd, Chichester},\ \bibinfo {year} {2003})\BibitemShut {NoStop}%
\bibitem [{\citenamefont {Angeli}\ and\ \citenamefont {Marinova}(2013)}]{Angeli:2013epw}%
  \BibitemOpen
  \bibfield  {author} {\bibinfo {author} {\bibfnamefont {I.}~\bibnamefont {Angeli}}\ and\ \bibinfo {author} {\bibfnamefont {K.~P.}\ \bibnamefont {Marinova}},\ }\href {https://doi.org/10.1016/j.adt.2011.12.006} {\bibfield  {journal} {\bibinfo  {journal} {Atom. Data Nucl. Data Tabl.}\ }\textbf {\bibinfo {volume} {99}},\ \bibinfo {pages} {69} (\bibinfo {year} {2013})}\BibitemShut {NoStop}%
\bibitem [{\citenamefont {Schwierz}\ \emph {et~al.}(2007)\citenamefont {Schwierz}, \citenamefont {Wiedenh{\"o}ver},\ and\ \citenamefont {Volya}}]{Schwierz2007}%
  \BibitemOpen
  \bibfield  {author} {\bibinfo {author} {\bibfnamefont {N.}~\bibnamefont {Schwierz}}, \bibinfo {author} {\bibfnamefont {I.}~\bibnamefont {Wiedenh{\"o}ver}},\ and\ \bibinfo {author} {\bibfnamefont {A.}~\bibnamefont {Volya}},\ }\href@noop {} {\bibinfo {title} {Parameterization of the {W}oods-{S}axon potential for shell-model calculations}} (\bibinfo {year} {2007}),\ \Eprint {https://arxiv.org/abs/0709.3525} {arXiv:0709.3525 [nucl-th]} \BibitemShut {NoStop}%
\bibitem [{\citenamefont {Iachello}\ and\ \citenamefont {Van~Isacker}(1991)}]{IachelloVanIsacker1991}%
  \BibitemOpen
  \bibfield  {author} {\bibinfo {author} {\bibfnamefont {F.}~\bibnamefont {Iachello}}\ and\ \bibinfo {author} {\bibfnamefont {P.}~\bibnamefont {Van~Isacker}},\ }\href@noop {} {\emph {\bibinfo {title} {The Interacting Boson-Fermion Model}}},\ Cambridge Monographs on Mathematical Physics\ (\bibinfo  {publisher} {Cambridge University Press},\ \bibinfo {address} {Cambridge},\ \bibinfo {year} {1991})\BibitemShut {NoStop}%
\bibitem [{\citenamefont {Dellagiacoma}(1988)}]{Dellagiacoma1988}%
  \BibitemOpen
  \bibfield  {author} {\bibinfo {author} {\bibfnamefont {F.}~\bibnamefont {Dellagiacoma}},\ }\emph {\bibinfo {title} {Beta Decay of Odd-Mass Nuclei in the Interacting Boson-Fermion Model}},\ \href@noop {} {Ph.D. thesis},\ \bibinfo  {school} {Yale University} (\bibinfo {year} {1988}),\ \bibinfo {note} {unpublished}\BibitemShut {NoStop}%
\bibitem [{\citenamefont {Dellagiacoma}\ and\ \citenamefont {Iachello}(1989)}]{DellagiacomaIachello1989}%
  \BibitemOpen
  \bibfield  {author} {\bibinfo {author} {\bibfnamefont {F.}~\bibnamefont {Dellagiacoma}}\ and\ \bibinfo {author} {\bibfnamefont {F.}~\bibnamefont {Iachello}},\ }\href {https://doi.org/10.1016/0370-2693(89)91434-2} {\bibfield  {journal} {\bibinfo  {journal} {Phys. Lett. B}\ }\textbf {\bibinfo {volume} {218}},\ \bibinfo {pages} {399} (\bibinfo {year} {1989})}\BibitemShut {NoStop}%
\bibitem [{\citenamefont {Castillo}\ \emph {et~al.}(2026)\citenamefont {Castillo}, \citenamefont {Frycz},\ and\ \citenamefont {Men{\'e}ndez}}]{Castillo:2026vbf}%
  \BibitemOpen
  \bibfield  {author} {\bibinfo {author} {\bibfnamefont {D.}~\bibnamefont {Castillo}}, \bibinfo {author} {\bibfnamefont {D.}~\bibnamefont {Frycz}},\ and\ \bibinfo {author} {\bibfnamefont {J.}~\bibnamefont {Men{\'e}ndez}},\ }\href@noop {} {\bibinfo {title} {{Possible Solution to the Gallium Anomaly? Nuclear Transition Densities}}} (\bibinfo {year} {2026}),\ \Eprint {https://arxiv.org/abs/2611.09788} {arXiv:2611.09788 [nucl-th]} \BibitemShut {NoStop}%
\bibitem [{\citenamefont {Bohr}\ and\ \citenamefont {Mottelson}(1969)}]{BohrMottelson1969}%
  \BibitemOpen
  \bibfield  {author} {\bibinfo {author} {\bibfnamefont {A.}~\bibnamefont {Bohr}}\ and\ \bibinfo {author} {\bibfnamefont {B.~R.}\ \bibnamefont {Mottelson}},\ }\href@noop {} {\emph {\bibinfo {title} {Nuclear Structure, Vol. I: Single-Particle Motion}}}\ (\bibinfo  {publisher} {W. A. Benjamin},\ \bibinfo {address} {New York},\ \bibinfo {year} {1969})\BibitemShut {NoStop}%
\bibitem [{\citenamefont {Barea}\ \emph {et~al.}(2015)\citenamefont {Barea}, \citenamefont {Kotila},\ and\ \citenamefont {Iachello}}]{Barea2015}%
  \BibitemOpen
  \bibfield  {author} {\bibinfo {author} {\bibfnamefont {J.}~\bibnamefont {Barea}}, \bibinfo {author} {\bibfnamefont {J.}~\bibnamefont {Kotila}},\ and\ \bibinfo {author} {\bibfnamefont {F.}~\bibnamefont {Iachello}},\ }\href {https://doi.org/10.1103/PhysRevC.91.034304} {\bibfield  {journal} {\bibinfo  {journal} {Phys. Rev. C}\ }\textbf {\bibinfo {volume} {91}},\ \bibinfo {pages} {034304} (\bibinfo {year} {2015})}\BibitemShut {NoStop}%
\end{thebibliography}%
\end{document}